\documentclass[11pt,a4paper]{article}
\usepackage[utf8]{inputenc}
\usepackage[T1]{fontenc}
\usepackage{lmodern}
\usepackage[margin=2.6cm]{geometry}
\usepackage{amsmath,amssymb,booktabs,graphicx,caption,setspace}
\graphicspath{{figures/}{./}}
\DeclareGraphicsExtensions{.pdf,.png,.jpg}
\usepackage[style=apa,backend=biber,natbib=true,sorting=nyt,sortcites=true,giveninits=true,uniquename=false,uniquelist=false]{biblatex}
\DeclareNameAlias{sortname}{family-given}
\usepackage{xcolor}
\usepackage[colorlinks=true,citecolor=blue!55!black,linkcolor=blue!55!black,urlcolor=blue!55!black]{hyperref}
\title{Scientific Disruptiveness Does Not Decline with Career Age}
\author{Christian Rutzer \and Dragan Filimonovic\thanks{Both authors: Center for Innovation Economics Basel (CIEB), Faculty of Business and Economics, University of Basel, Peter Merian-Weg 6, 4002 Basel, Switzerland. Corresponding author \href{mailto:christian.rutzer@unibas.ch}{christian.rutzer@unibas.ch}.}}
\date{}
\begin{document}
\maketitle

\begin{abstract}
\noindent In a recent \textit{Science} article, \citet{cui2026aging} find that researchers' share of highly disruptive papers declines as their careers advance and attribute this decline to aging. They classify a paper as highly disruptive if its CD index (CD10) is among the top ten percent of all papers, using a single threshold pooled across all publication years from 1960 to 2010. However, CD scores have declined across science over the past decades \citep{park2023papers}, and because careers advance in step with calendar time, such a pooled threshold could turn this general decline into an apparent career decline. To test this, we use Cui et al.'s author records and classify the same papers against thresholds specific to each field and publication year. Researchers' share of highly disruptive papers then remains nearly stable, with a statistically insignificant increase of 0.07 percentage points per decade of career age instead of a decline of 3.31. The result holds for other cutoffs and a shorter citation window. As a second test, we compare established and early career researchers publishing in the same field and year, who are equally affected by the general decline in CD scores. Apart from authors in their first publication year, established researchers do not have a lower share of highly disruptive papers. Taken together, our results suggest that the career decline reported by Cui et al. reflects calendar time rather than career age.
\end{abstract}

\section{Introduction}
\label{sec:introduction}

\begin{figure}[!htb]
\centering
\includegraphics[width=0.7\linewidth]{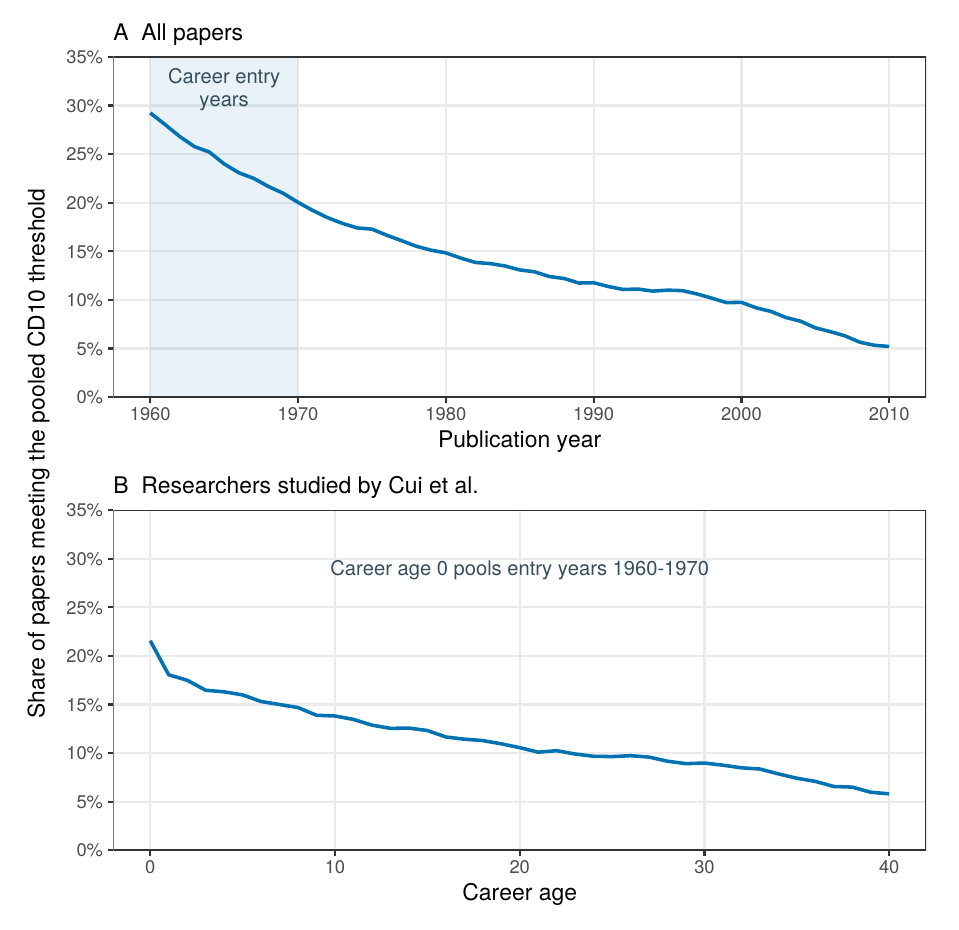}
\caption{Share of highly disruptive papers under the pooled threshold used by Cui et al., by publication year for all papers (Panel A) and by career age for the researchers they study (Panel B). Since these researchers all started publishing between 1960 and 1970 (shaded in Panel A), the two shares fall in a similar way.}
\label{fig:raw_cd10}
\end{figure}

Does scientific work become less disruptive as researchers advance through their careers? In an article published in \textit{Science}, \citet{cui2026aging} address this question by following researchers whose publication careers span at least forty years. They find that the share of highly disruptive papers declines as their careers advance and interpret this pattern as a shift from disruptive to recombinatorial contributions. We revisit their finding and show that the apparent decline disappears once we account for the overall trend in measured disruption over calendar time \citep{park2023papers}, and that established researchers are not less disruptive than early career researchers publishing at the same time. To see why the decline may reflect this general trend, consider how Cui et al.\ measure disruption. They use the CD index \citep{funk2017dynamic,wu2019large}, which ranges from $-1$ to 1. The index is higher the more later papers cite a paper but not its references, that is, the more the paper replaces the earlier work it builds on as the basis for later research. Cui et al.\ calculate the index using citations in the ten years following publication (CD10) and classify papers as highly disruptive if their scores fall in the top ten percent across all publication years. The same threshold thus applies to papers published decades apart. However, because CD scores decline over time \citep{park2023papers}, the share of papers published in a given year that meet this threshold falls from 29 percent in 1960 to 5 percent in 2010 (Figure~\ref{fig:raw_cd10}, Panel~A). All researchers studied by Cui et al. started publishing between 1960 and 1970, so their early papers were much more likely to lie above this threshold than their later ones. As a result, their share of highly disruptive papers could decline with career age under the pooled threshold (Panel~B) even if their papers ranked just as high among papers of the same year throughout their careers. The pooled threshold can thus produce a career decline even without any effect of aging.

To distinguish the career decline from the general decline, we revisit their analysis using a separate threshold for each field and publication year, so that each paper is compared only with papers published in the same field and year, which face the same conditions, from citation practices and database coverage to the opportunities for new ideas that new technologies or methods create. For this revisit, we keep Cui et al.'s author records, the papers and their CD scores fixed, so that only the threshold changes.\footnote{Because Cui et al.'s CD10 scores are not publicly available, we calculate our own from the SciSciNet citation network \citep{lin2023scisci}. Under the pooled threshold, our career profiles closely resemble the published ones (Appendix~\ref{sec:published}).} Like Cui et al., we take the CD index as the measure of disruption and do not identify a causal effect of career age.

Under field-and-year-specific thresholds, the career decline disappears when we, as Cui et al. do, average researchers' shares of highly disruptive papers at each career age. This also holds in regressions with author fixed effects, which compare each researcher only with themselves. In these regressions, the linear slope changes from $-$3.31 (\(p<0.001\)) percentage points per decade of career age under the pooled threshold to a statistically insignificant 0.07 (\(p=0.102\)). The career decline thus reflects the general decline in CD scores. To examine this from another angle, we use a second test by comparing established with early career researchers who publish in the same field and year. For this test, the choice of threshold should hardly matter, because the general decline in CD scores affects both groups alike. Their shares of highly disruptive papers should therefore be similar if the career decline reflects calendar time, but lower for established researchers if it reflects career age. We find no evidence to support the latter, under the pooled threshold as well as under field-and-year-specific thresholds. The only exception is authors in their first publication year, who have a higher share, consistent with evidence that teams with many beginners produce more disruptive work \citep{kamal2025beginners}. Finally, by holding the age composition of 1990 fixed, we show that the growing share of established researchers accounts for only about 1 percent of the general decline in highly disruptive papers (Section~\ref{sec:contemporary_extension}). The changing age composition of the scientific workforce thus does not explain the general decline, because, as our results show, this decline is about as large among early career as among established researchers.

Our results matter for policies that aim to promote disruptive research. Cui et al.'s findings have been used to argue for empowering students and postdoctoral researchers, given that this is the career stage at which scientists are most likely to produce transformative work \citep{dohnany2026bottom}. The same premise appears in current US science policy, where the administration's research and development priorities for fiscal year 2028 advocate stronger support for early career researchers on the grounds that research creativity is often highest at this stage \citep{kratsios2026priorities}. Our results, however, do not support this premise, so shifting support from established to early career researchers would possibly do little to increase disruptive work. The higher share in the first publication year does not change this, because career policies concern researchers establishing themselves in academia, such as postdocs and assistant professors. Since the changing age composition of the workforce does not drive the general decline either, measures to make science more disruptive again should reach researchers at all career stages. As examples of such measures, \citet[p.~143]{park2023papers} suggest that universities could ``forgo the focus on quantity, and more strongly reward research quality'' and that funders could invest in ``riskier and longer-term individual awards that support careers and not simply specific projects''.

Beyond these policy implications, our paper contributes to three areas of research. The first uses the CD index to relate disruption to characteristics of researchers and teams, such as team size \citep{wu2019large}, remote collaboration \citep{lin2023remote}, the proportion of beginners \citep{kamal2025beginners}, productivity \citep{li2024productive} and the timing of highly cited work \citep{chen2025hot}. Most closely related to our study are papers that examine how disruption changes over the career. For computer scientists and physicists, \citet{li2025peak} find that the most disruptive paper comes earlier in the career than a random order of papers would imply. Once CD scores are standardized within each publication year, however, computer scientists reach this peak later than expected. Li et al. conclude that the view of senior scientists as less disruptive is likely influenced by the general decline in disruption, but they do not examine this further. \citet{deng2026persistent} extend the analysis of Cui et al.\ to persistent disruption, also using pooled thresholds.\footnote{A short companion letter, currently under review, uses only the data released by Deng et al.\ to briefly examine whether their finding that persistent disruption rises with career age depends on pooled thresholds.} The second area concerns the decline in CD scores over time \citep{park2023papers} and the debate on whether it reflects a change in science or features of the measure and data, such as citation inflation \citep{petersen2024disruption,petersen2025reanalysis} and missing references \citep{holst2026dataset,park2026reply}. We link these two areas by separating the apparent decline over researchers' careers from the general decline in CD scores over calendar time, and by testing directly whether researchers at different career stages differ when they publish at the same time.

A third area studies age and scientific creativity more broadly and finds that the age at which researchers make their most important contributions has risen over the twentieth century \citep{jones2011age}. It also shows that the timing of a researcher's highest-impact work within the career is largely random \citep{sinatra2016quantifying} and that leading scientists can slow the entry of new ideas into their fields \citep{azoulay2019funeral}. The career decline reported by Cui et al.\ seems at odds with the random timing of highest-impact work, because it implies that highly disruptive work concentrates early in the career. Our results resolve this tension, because the decline disappears once each paper is compared with papers from the same field and year.

The remainder of the paper is organized as follows. Section~\ref{sec:data} describes the CD index and the data. Section~\ref{sec:approach} explains the thresholds and regressions. Section~\ref{sec:results} presents the career profiles, within-author results and robustness checks. Section~\ref{sec:contemporary_extension} compares researchers at different career stages within the same field and year. Section~\ref{sec:conclusion} discusses our results and concludes.
\section{The disruptiveness measure and data}\label{sec:data}

\subsection{The CD index}

We use the same CD index formula as \citet{cui2026aging}. In the notation of \citet{wu2019large}, the index is given by
\[
 CD=\frac{N_i-N_j}{N_i+N_j+N_k},
\]
where \(N_i\) counts later papers citing the focal paper but none of its references, \(N_j\) later papers citing both, and \(N_k\) later papers citing its references but not the focal paper. Values close to one indicate disruptive papers and values close to minus one consolidating papers \citep{funk2017dynamic}.

Following \citet{cui2026aging}, we count citing papers published within ten years, from \(T+1\) through \(T+10\) for a focal paper published in year \(T\) (CD10).\footnote{As a supplementary analysis, we use CD5, which counts citing papers published within five years.}

\subsection{Data sources and paper eligibility}
\label{sec:cui_data}

Our first source is the author records of \citet{cui2026aging}, released on the Open Science Framework (\href{https://osf.io/8m7pg/}{OSF node 8m7pg}), which list each author's papers and first and last publication year. They also include the career curves of their figure but not the CD10 score of each paper, so we calculate our own scores from SciSciNet, our second source. Like the data of Cui et al., SciSciNet is based on the Microsoft Academic Graph, so we can link their paper lists to our scores through its paper identifiers.

We calculate CD10 scores for the papers of the researchers we study and for the reference population that defines the thresholds. Following \citet{cui2026aging}, we restrict both to records classified as \texttt{Journal} in SciSciNet and count only citations between these records.\footnote{\citet{park2026reply} likewise describe filtering by document type, in our case the \texttt{Journal} type in SciSciNet, as a standard scientometric safeguard.} We study papers published from 1960 through 2010. Because SciSciNet records citations only through 2020, 2010 is the last year with a complete ten-year window. For all papers, we count references to earlier records of any year, including those published before 1960. Otherwise the reference lists of papers from the 1960s would be cut off, and these papers would appear more disruptive, a bias that \citet{macher2024secular} document for patents.

Following \citet{lin2022directions,lin2026displacement}, we further require that a paper cites at least one other \texttt{Journal} record and is cited by at least one within the ten-year window.\footnote{These requirements apply to the researchers' papers and to the reference population alike. Appendix~\ref{sec:eligibility} reports how many papers they exclude and how this affects coverage across career ages.} The first requirement matters because a cited paper without references scores one by construction, as no later paper can cite its references, and references are often missing in SciSciNet, especially for older papers \citep{holst2026dataset}. Including such papers would inflate the share of highly disruptive papers in early years. The second requirement is needed because a paper without citations has no defined score. We also remove 317,795 records that SciSciNet dates years after their publication, mostly older papers that publishers put online later (Appendix~\ref{sec:misdated}, which also shows that keeping them as citing papers does not affect our results). We refer to the remaining papers as eligible. In the 16 fields we study (Section~\ref{sec:author_sample}), 19,714,176 papers published from 1960 through 2010 are eligible.

\subsection{Author samples and career age} \label{sec:author_sample}

We use two author samples. Our long career sample follows Cui et al. Because their released author records do not indicate which authors belong to this sample, we apply the selection rules of their released code, which keep only authors who meet three conditions at once, a recorded start year between 1960 and 1970, a career of at least forty years and at least five papers (Section~\ref{sec:results}). Using the released start years and paper lists, we link 99.7\% of these 71,667 authors and 97.2\% of their 6,256,155 author-paper pairs to SciSciNet. Of the linked authors, 67,667 can be assigned to one of the ten field groups and have papers within career ages 0 through 40, and 60,869 of them have at least one eligible paper as described in Section~\ref{sec:cui_data}.\footnote{Because our linked data and our own CD10 scores determine which papers are included, the sample does not exactly match the final estimation sample of Cui et al.} Under the pooled threshold, our average career curves closely reproduce the 410 values reported by Cui et al. These values are the average shares of highly disruptive papers at each career age in each of the ten fields, and our values differ from them by only 1.73 percentage points on average (Appendix~\ref{sec:published}).

In addition, a broader sample of all 8.20 million SciSciNet authors with at least five \texttt{Journal} papers from 1950 onward, the same minimum that Cui et al.\ use, allows us to compare researchers at different career stages who publish in the same field and year (Section~\ref{sec:contemporary_extension}). We impose no minimum career length on this sample, so that the early career groups are not limited to researchers who later have long careers.

We define career age as the number of years since the author's first recorded publication. In the long career sample, this is the first publication year released by Cui et al. In the broader sample, it is the year of the author's earliest \texttt{Journal} paper in SciSciNet, including papers from before 1950, so that authors who started publishing earlier are not counted as beginners. In both samples, we count career age from this first publication even if it has no CD10 score, so that missing references do not shift an author's career age.

Before applying the eligibility criteria, we assign fields to authors and papers using the broadest disciplines in the Microsoft Academic Graph (Level~0). Cui et al.\ combine 16 of these fields into ten field groups. We restrict both authors and papers to these 16 fields, which excludes the three Arts and Humanities fields (Art, History and Philosophy) and records without any Level~0 field,\footnote{Including the excluded papers in the reference population and author profiles changes average shares by less than 0.5 percentage points and slopes from regressions with author fixed effects by less than 0.1 percentage points per decade.} but keep the 16 fields separate when calculating field-and-year-specific thresholds.\footnote{We do not use Cui et al.'s ten groups for the thresholds, because CD scores differ widely between the fields within a group. In 1990, for example, the threshold for the top ten percent is 0.04 in Psychology and 0.50 in Political science, both part of their Social Sciences group.} Like Cui et al., we assign each author of the long career sample to the group of the Level~0 field that appears most often on their released publication lists (Appendix~\ref{sec:field_assignment} excludes authors with ties). Eligible papers outside that field are still included in the author's share of highly disruptive papers, and each paper is compared with the threshold of its own field.

\section{Empirical approach}\label{sec:approach}

\subsection{Field-and-year-specific threshold}

We classify paper \(p\) with CD10 score \(D_p\) as highly disruptive if its score reaches the 90th percentile of a reference population \(G\),

\begin{equation}
 Z_{pG}=\mathbf{1}\{D_p\geq Q_{0.90}(D\mid G)\}.
 \label{eq:threshold}
\end{equation}

\begin{figure}[!htb]
\centering
\includegraphics[width=0.8\linewidth]{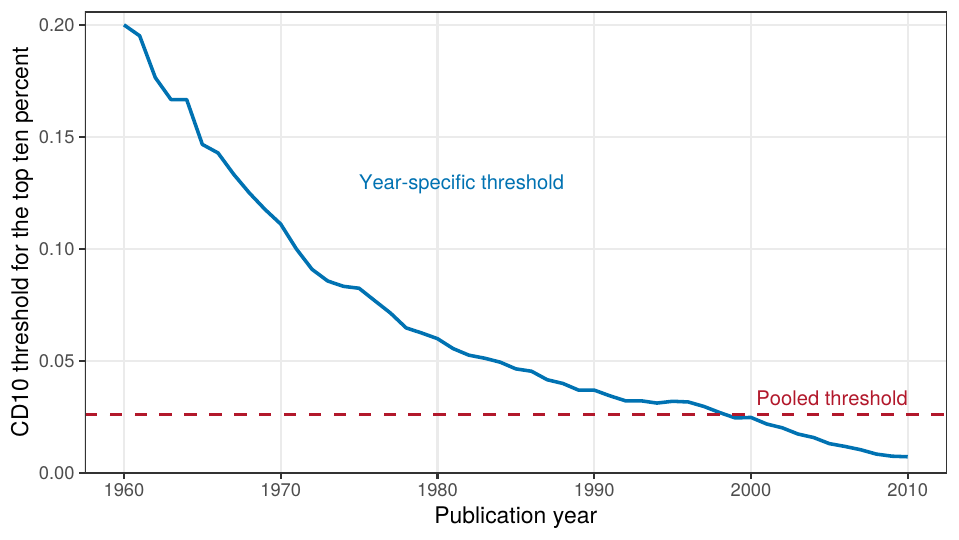}
\caption{CD10 threshold for the top ten percent by publication year. The solid line shows the threshold calculated separately for each publication year, the dashed line the pooled threshold calculated from all papers published from 1960 through 2010. Both are based on the reference population of all eligible papers in the ten field groups.}
\label{fig:cutoffs}
\end{figure}

We use two reference populations to calculate the threshold. The first, used by Cui et al., consists of all eligible papers published from 1960 through 2010. We call the resulting threshold the pooled threshold, because it pools all publication years. The second consists only of the papers from the same field and year as the focal paper, and we call the resulting thresholds field-and-year-specific.\footnote{Table~\ref{tab:field_benchmarks} also reports thresholds specific only to field or only to publication year.} These thresholds compare each focal paper with papers published under the same conditions, from citation practices and database coverage to the opportunities for new ideas that new technologies or methods create, and thus account for the general decline in CD scores.
The pooled threshold does not take this decline into account, because a paper counts as highly disruptive if its CD10 score is at least 0.026, regardless of when it was published. Because scores fall over time, the year-specific threshold for the top ten percent falls from 0.200 in 1960 to 0.007 in 2010 and is below the pooled threshold from 1999 onward as Figure~\ref{fig:cutoffs} shows.

One might object that thresholds calculated for each field and year leave no room for change over the career, because they classify exactly ten percent of the papers in each field and year as highly disruptive. However, the papers of the researchers we study make up only between 1.7\% and 21.4\% of the reference population in a given year, with the highest shares in the 1970s and 1980s, so their share of highly disruptive papers can still rise or fall with career age. As a direct test, we recalculate the thresholds without these papers, which does not change our conclusions (Section~\ref{sec:robustness}).

\subsection{Long career profiles and within-author comparisons}

We apply both thresholds to the papers of the long career sample (Section~\ref{sec:author_sample}). As in Cui et al., our career profiles show, at each career age, the share of an author's papers that meet the threshold, averaged across the authors with at least one paper at that career age. Each author thus has equal weight at a given career age, regardless of how many papers the author publishes at that age.

However, not every author has an eligible paper at every career age, mainly because many papers from an author's first publication year have no references in the citation network. Of the authors with a paper in their first publication year, only 43.78\% have an eligible one, compared with 85.22\% of the authors publishing at career age 40. The authors observed at each career age therefore differ, so differences across career ages in the profiles may partly reflect stable differences between these authors, such as their ability or research style.\footnote{Appendix~\ref{sec:career_coverage} reports how many authors are observed at each career age, why papers are excluded and two checks suggesting that this selection does not drive our results.} To remove such differences, we also estimate regressions with author fixed effects. Author fixed effects do not account for the general decline in CD scores, and adding year fixed effects would not identify the effect of career age, because for each author the publication year equals the entry year plus career age. Instead, the field-and-year-specific thresholds account for the general decline, and we estimate each regression under both thresholds.

We estimate the following regression with author fixed effects,
\begin{equation}
 s_{iaG}=\alpha_i+\sum_{k=1}^{40}\beta_{kG}\mathbf{1}\{a=k\}+\varepsilon_{iaG},
 \label{eq:fe_profile}
\end{equation}
where \(s_{iaG}\) is the share of author \(i\)'s papers at career age \(a\) that meet threshold \(G\), as in the career profiles, and \(\alpha_i\) is the author fixed effect. The coefficients \(\beta_{kG}\) measure the share at career age \(k\) relative to career age 0. To summarize each profile in a single number, we also estimate a linear slope,

\begin{equation}
 s_{iaG}=\alpha_i+\gamma_G\,a+\varepsilon_{iaG},
 \label{eq:fe_slope}
\end{equation}
where career age enters in years and the share in percent, so \(\gamma_G\) is the change in percentage points per year of career age. Because yearly changes are small, we report \(10\gamma_G\), the change over a decade of career age.\footnote{Authors with an eligible paper at only one career age, 6.1 percent of the 60,869 authors, remain in the sample but do not contribute to the estimates.} We cluster standard errors by author, because each author is observed at several career ages, and by publication year, because all papers of a year are classified against the same thresholds and share the same citation conditions.

\section{Disruptiveness over scientists' careers}
\label{sec:results}

\subsection{Career profiles and within-author regressions}\label{sec:share_results}\label{sec:fe_results}

\begin{figure}[htbp]
\centering
\includegraphics[width=\linewidth]{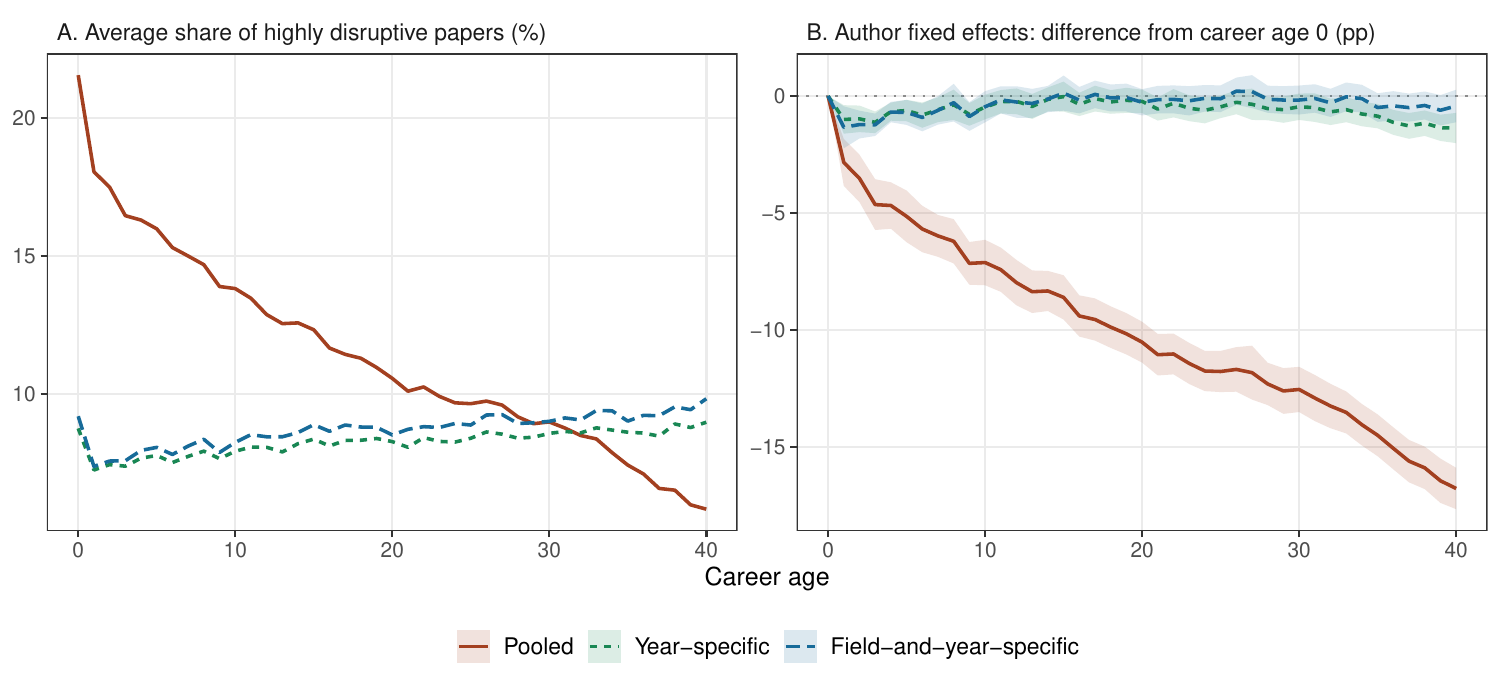}
\caption{Career profiles of the researchers studied by Cui et al.\ under three thresholds. Panel A shows the average share of highly disruptive papers at each career age. Panel B shows the coefficient for each career age from regressions with author fixed effects, relative to career age 0. Shaded bands are 95\% confidence intervals based on standard errors clustered by author and by publication year. The three series differ only in the threshold. Papers, CD10 scores and authors are the same.}
\label{fig:main_career}
\end{figure}

We start, as Cui et al.\ do, with simple averages across authors. As Panel A of Figure~\ref{fig:main_career} shows, the share of highly disruptive papers under the pooled threshold falls from 21.56\% at career age 0 to 5.81\% at career age 40. As Figure~\ref{fig:published_comparison} in Appendix~\ref{sec:published} shows, this decline appears in each of the ten broad scientific fields used by \citet{cui2026aging}.

When we use field-and-year-specific thresholds instead, the decline vanishes. The share is then 9.18\% at career age 0, drops to 7.36\% at career age 1 and rises slowly again to 9.82\% at career age 40 (Figure~\ref{fig:main_career}, Panel A).

Panel B of Figure~\ref{fig:main_career} shows the results of the regressions with author fixed effects defined in Equation~\eqref{eq:fe_profile}. They confirm the descriptive pattern. Under the pooled threshold, the coefficients fall steadily with career age. In contrast, under field-and-year-specific thresholds, the coefficients stay close to zero. They are negative in the first decade, by 0.28 to 1.34 percentage points and mostly statistically significant. This reflects the comparatively high share at career age 0, which also appears in the comparisons of career groups (Section~\ref{sec:contemporary_extension}). We nevertheless keep career age 0 as the reference, following Cui et al. After the first decade, from career age 10 to 39, the coefficients lie between $-$0.61 and 0.21 percentage points, with slightly negative values toward the end of the career, and none of these 30 coefficients is statistically significant at the five percent level. Grouped into career stages, the shares at career ages 20 through 29 and 30 through 40 do not differ significantly from those at career ages 10 through 19 either (Table~\ref{tab:career_stage_bins} in Appendix~\ref{sec:author_fe}). Table~\ref{tab:author_fe} reports the linear slopes of Equation~\eqref{eq:fe_slope}. Under the pooled threshold, the slope is $-$3.31 percentage points per decade of career age ($p<0.001$). Under field-and-year-specific thresholds, it is 0.07 percentage points per decade ($p=0.102$). It stays between $-$0.07 and 0.11 percentage points per decade when we drop career age 0, start at career age 10, or exclude authors whose recorded careers end exactly at career age 40. In relative terms, Poisson regressions with author fixed effects give a decline of 26.6 percent per decade under the pooled threshold and a change of 0.9 percent under field-and-year-specific thresholds ($p=0.097$; Table~\ref{tab:poisson} in Appendix~\ref{sec:author_fe}).

The same holds within each of the ten fields (Appendix~\ref{sec:field_assignment}). Across the ten fields (Table~\ref{tab:domain_endpoints}), the linear slope of Equation~\eqref{eq:fe_slope} ranges from $-$5.26 to $-$2.42 percentage points per decade of career age under the pooled threshold. Under field-and-year-specific thresholds, it ranges from $-$0.76 to 0.90 and is significantly negative only in Chemistry and in Earth and Environmental Science, and even there it is less than a fifth of the decline under the pooled threshold. Finally, we ask which part of the field-and-year-specific thresholds removes the decline (Table~\ref{tab:field_benchmarks}). A threshold specific to each field but pooled across years leaves a slope of $-$3.50 percentage points per decade, even slightly steeper than the $-$3.31 under the pooled threshold. A threshold specific to the publication year reduces it to $-$0.16, a twentieth of the decline under the pooled threshold, although statistically significant ($p<0.001$), and only thresholds specific to both field and year remove it entirely. Both are needed because CD scores differ across fields not only in level but also in how fast they decline.

\subsection{Robustness checks}\label{sec:robustness}

We next examine whether the difference between the results under the two thresholds depends on four choices in our design. The career decline under the pooled threshold remains pronounced when we exclude authors with tied field assignments (Appendix~\ref{sec:field_assignment}), use the top five or twenty percent as the cutoff (Appendix~\ref{sec:top_tail}), or shorten the citation window to five years (Appendix~\ref{sec:cd5}). By contrast, under field-and-year-specific thresholds, the slopes again remain close to zero in all three checks. Finally, as a direct test of the concern discussed in Section~\ref{sec:approach}, we exclude the researchers' own papers from the reference population. The slopes are then $-$3.26 and 0.17 percentage points per decade under the pooled and field-and-year-specific thresholds, respectively (both \(p<0.001\)), so that field-and-year-specific thresholds show a small increase instead of a pronounced decline.

Taken together, the career decline under the pooled threshold mirrors the general decline in CD scores over time documented by \citet{park2023papers}.

\section{Comparing disruptiveness between career stages in the same field and year}
\label{sec:contemporary_extension}

In Section~\ref{sec:results}, we followed researchers with long careers and compared papers they published decades apart. Using the broader sample introduced in Section~\ref{sec:author_sample}, we now compare researchers at different career stages but in the same field and year. Because they publish in the same field and year, a general decline in CD scores would affect all of them alike, so the choice of threshold should hardly matter. But if disruptiveness falls with career age, established researchers should have a lower share of highly disruptive papers than early career researchers.

We consider five pairs of career groups. The baseline pairs career ages 0 through 5 with 20 through 40. Two variants change the earlier group to career ages 1 through 5, which excludes the first publication year given evidence of higher disruption in teams with many beginners \citep{kamal2025beginners}, or to 6 through 10. The other two compare career ages 20 through 29 and 30 through 40 with 10 through 19. The analysis runs from 1990, when the 1950 entry cohort reached career age 40, to 2010, the last year with a full ten-year citation window.

For each pair, we estimate
\[
 s_{ify}=\gamma_{fy}+\delta\,L_{iy}+u_{ify}
\]
by weighted least squares under each threshold, where \(s_{ify}\) is the share of author \(i\)'s papers published in field \(f\) in year \(y\) that are highly disruptive, as in the career profiles, \(\gamma_{fy}\) are field-by-year fixed effects and \(L_{iy}\) equals one if author \(i\) belongs to the later career group in year \(y\) and zero if the author belongs to the earlier group. Authors who publish in several fields in a year enter once for each field. The weight of author \(i\) of group \(g\) is \(w_{igfy}=\pi_{fy}/(T\,N_{gfy})\), where \(\pi_{fy}\) is the field's share of all eligible papers published in year \(y\), \(N_{gfy}\) is the number of authors of group \(g\) in that field and year, and \(T=21\) is the number of years. Within a field and year, each group thus has the same total weight, \(\pi_{fy}/T\), shared equally among its authors. The coefficient \(\delta\) is therefore an average of the differences between the two groups within each field and year, in which fields count by their share of papers and every year counts equally. Standard errors are clustered by author and by field and year.\footnote{Each of the 336 combinations of the 16 fields and 21 years has at least 25 authors in both groups of every comparison, so the group averages do not depend on a few authors.} This comparison does not include author fixed effects, because for researchers observed in only one career group between 1990 and 2010 such effects would absorb exactly the level that distinguishes early career from established researchers. The difference between the groups would then rest only on the few researchers who move from the earlier to the later group and would again compare the same researchers over time, as the regressions in Section~\ref{sec:results} already do.

\begin{figure}[!htb]
\centering
\includegraphics[width=\linewidth]{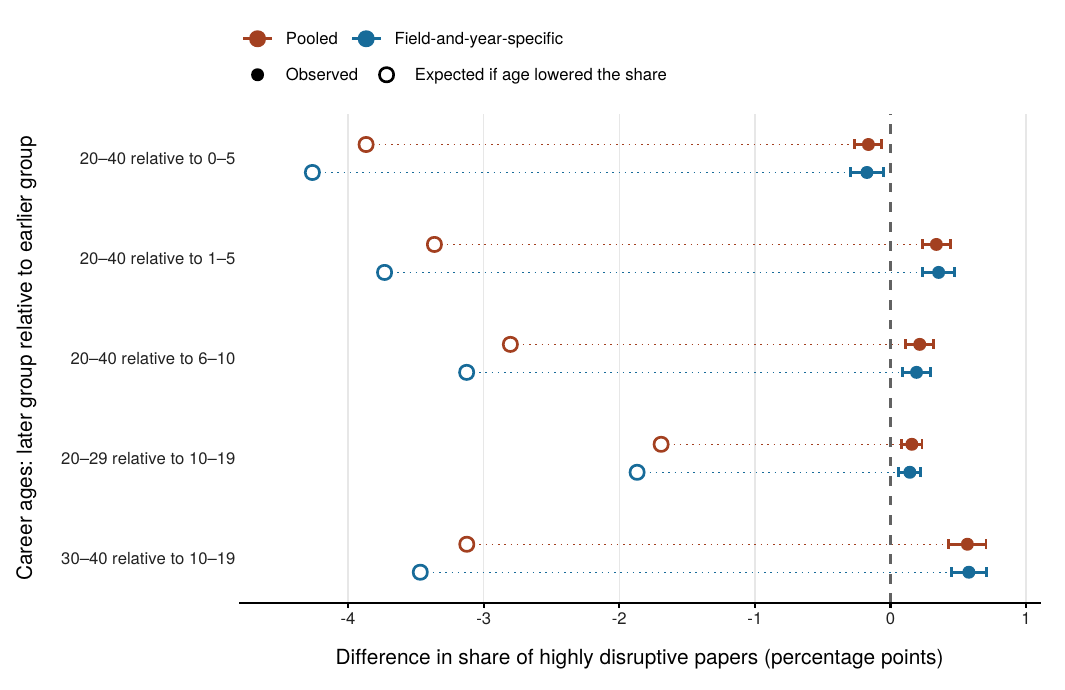}
\caption{Difference in the share of highly disruptive papers between later and earlier career groups in the broader author sample publishing in the same field and year. Filled points show the share of highly disruptive papers in the later group minus that in the earlier group, in percentage points, under the pooled threshold and under field-and-year-specific thresholds. Hollow points show the difference one would expect if the career decline under the pooled threshold in the long career sample (Figure~\ref{fig:main_career}) were driven entirely by career age, holding everything else constant (Section~\ref{sec:contemporary_extension} and Appendix~\ref{sec:expected}). Positive values indicate a higher share in the later career group. All five comparisons use the same 336 combinations of field and publication year from 1990 through 2010 and the same field weights (Section~\ref{sec:contemporary_extension}). Bars show 95\% confidence intervals based on standard errors clustered by author and by field and year.}
\label{fig:contemporary}
\end{figure}

To judge how large the estimated differences are, we calculate the differences one would expect if the career decline under the pooled threshold in the long career sample (Figure~\ref{fig:main_career}) were driven entirely by career age, holding everything else constant. Figure~\ref{fig:contemporary} shows these expected differences as hollow points, and Appendix~\ref{sec:expected} describes the calculation.

Across all five comparisons, the pooled and field-and-year-specific thresholds yield nearly identical differences in the share of highly disruptive papers between the later and the earlier group for 1990–2010 (Figure~\ref{fig:contemporary}). As the hollow points show, if the career decline under the pooled threshold were driven entirely by career age, established researchers would have about half the share of highly disruptive papers of early career researchers in the same field and year, or 4.26 percentage points less. Instead, their share is only 0.17 percentage points, or 2 percent, lower than that of early career researchers (\(p=0.006\)), and this difference arises entirely from authors in their first publication year. In the other four comparisons, which do not include the first publication year, the later career group has a higher share, by 0.14 to 0.58 percentage points, whereas an effect of career age would imply a lower share, by 1.87 to 3.73 percentage points. These higher shares are smaller without weights (Table~\ref{tab:career_stage_contemporary} in Appendix~\ref{sec:career_stages}), so we do not interpret them as an increase with career age. Our comparisons between career stages thus also confirm the result of Section~\ref{sec:results} that the career decline under the pooled threshold largely reflects the general decline in CD scores over calendar time.

Finally, we examine how much of the decline in the share of highly disruptive papers can be attributed, in an accounting sense, to the aging of the scientific workforce, as suggested by \citet{cui2026aging}. In the broader sample, the share of author-paper pairs attributable to researchers at career ages 20 through 40 rises from 15 percent in 1990 to 24 percent in 2010. Over the same period, the share of highly disruptive papers under the pooled threshold falls from 8.55 to 3.06 percent. The decline is similar at every career stage and ranges from 5.1 to 5.9 percentage points across the stages we distinguish (career ages 0 through 5, 6 through 9, 10 through 19, 20 through 29 and 30 through 40). To isolate the contribution of the changing career-stage composition, we weight each group's 2010 share of highly disruptive papers by its 1990 share of author-paper pairs. This gives a 2010 share of 3.12 percent, compared with the observed 3.06 percent. The shift toward later career stages thus accounts for 0.06 percentage points, or about 1 percent of the overall decline of 5.49 percentage points.\footnote{Evaluating the same shift in composition using the 1990 group-specific disruption rates gives a contribution of 0.5 percent of the overall decline.}

\section{Conclusion}\label{sec:conclusion}

We asked whether the decline in disruption over scientists' careers reported by Cui et al. reflects career age or the general decline in CD scores over calendar time. To answer this question, we first reproduce their analysis with a threshold pooled across fields and publication years. As CD scores fell over time \citep{park2023papers}, a smaller share of papers met this threshold in later years, when the same researchers were later in their careers. We therefore compare each paper only with papers published in the same field and year. The decline then disappears, both in simple averages across researchers and in regressions with author fixed effects. We also compare researchers at different career stages who publish in the same field and year. If the career decline under the pooled threshold were driven entirely by career age, a simple calculation that holds everything else constant implies that established researchers would have about half the share of early career researchers. Instead, apart from authors in their first publication year, their share is not lower, regardless of the threshold. Finally, the changing age composition of the scientific workforce does not explain the general decline either, because the share of highly disruptive papers falls about as much among early career as among established researchers. Taken together, our results suggest that the career decline reported by Cui et al. largely reflects the general decline in CD scores over calendar time rather than an effect of career age.

Our study has several limitations. We reconstruct the CD10 scores from SciSciNet, because Cui et al.\ do not release their scores for individual papers. Our career profiles nevertheless closely match those they publish. We also date career entry by the first recorded paper, which is less reliable for researchers who started publishing before the 1970s, when SciSciNet covers fewer papers. The results for career age 0 warrant caution as well, because for more than half of the authors, the papers from their first publication year lack references or citations in our data. In addition, since each researcher's career age moves together with calendar time and researchers at different career stages in the same year belong to different entry cohorts, our estimates cannot identify a causal effect of aging. In the comparisons of career stages within the same field and year, early career and established researchers may differ in more than career age, for example if researchers who stay in science long enough to become established differ in ability from those who leave. Moreover, since a coauthored paper carries the same CD score for all its authors, our data cannot show what role each author plays in a paper. Nor can our analyses identify effects that older researchers have on others, for example as team leaders or supervisors.

For future studies that track disruption, impact or other citation-based measures over careers, our results imply that each paper should be compared with papers of the same field and year. In addition, comparing researchers at different career stages within the same field and year provides a complementary check. Both compare papers with work published at the same time, so that changes over time, for example in citation practices, do not distort the result.

Finally, for science policy that aims to foster more disruptive science, our findings offer little support for favoring early career researchers over established ones, for example in funding or leadership roles.

\section*{Author contributions}
Christian Rutzer contributed to conceptualization, data curation, formal analysis, investigation, methodology, software, visualization, preparation of the original draft, and review and editing. Dragan Filimonovic contributed to writing, review and editing.

\section*{Competing interests}
The authors declare no competing interests.

\section*{Funding information}
This research was supported by general funding from the Claudine und Hans-Heiner Zaeslin-Bustany-Stiftung.

\section*{Declaration of generative AI use in the writing process}
During the preparation of this work, the authors used Claude (Anthropic), ChatGPT (OpenAI) and DeepL to assist with code and text editing. After using these tools, the authors reviewed and edited the content as needed and take full responsibility for the content of the publication.

\begingroup
\singlespacing
\setlength{\bibitemsep}{0.10\baselineskip}
\printbibliography
\endgroup
\clearpage
\appendix
\counterwithin{figure}{section}
\counterwithin{table}{section}
\renewcommand{\thefigure}{\thesection\arabic{figure}}
\renewcommand{\thetable}{\thesection\arabic{table}}

\section{Network construction and inclusion criteria}
\label{sec:eligibility}

This appendix describes the citation network that we use to calculate CD scores and the criteria that determine which papers enter the analysis. The criteria apply alike to the papers of the researchers we study and to the reference populations from which the thresholds are calculated.

We restrict the network to publications classified as \texttt{Journal} in SciSciNet, both for the focal papers and for the citing and cited papers. This restricted network contains 90,764,813 publications and 1,192,159,319 citation links, after dropping the few links in which a paper cites itself, which are data errors. A CD score is undefined if, within the citation window, no later paper cites the focal paper or its references.

Within this network, we include only papers that have at least one reference in the restricted network and are cited at least once within the citation window. These requirements apply to the focal papers, whose CD scores we calculate, not to the papers that cite them. The eligible focal papers form the reference populations from which we calculate the thresholds. Table~\ref{tab:reference_base} reports their number and the pooled threshold for CD10 and CD5. For example, a paper that is cited six to ten years after publication but not earlier is eligible for CD10 but not for CD5, so the eligible papers differ between the two windows. Appendix~\ref{sec:cd5} therefore also compares the career-age slopes under CD10 and CD5 on the same papers.

\begin{table}[htbp]
\centering
\caption{Reference populations and pooled thresholds}
\label{tab:reference_base}
\small
\begin{tabular}{llrrrr}
\toprule
Window & Publication years & Papers & \shortstack{Pooled\\threshold} & \shortstack{Share at or\\above threshold} & \shortstack{Share with\\CD $=1$} \\
\midrule
CD10 & 1960 to 2010 & 19,714,176 & 0.026 & 10.01\% & 0.41\% \\
CD5 & 1960 to 2015 & 25,929,305 & 0.016 & 10.01\% & 0.43\% \\
\bottomrule
\end{tabular}
\begin{minipage}{\linewidth}\vspace{4pt}\footnotesize \emph{Notes.} The table covers all eligible papers in the 16 fields, not only those of the researchers in our samples. Eligible papers cite at least one other \texttt{Journal} record and are cited by at least one \texttt{Journal} record within the citation window. The pooled threshold is the 90th percentile of all CD scores across publication years. Papers exactly at the threshold count as highly disruptive. Due to this, the share is slightly higher than ten percent.\end{minipage}
\end{table}

\subsection{Misdated papers}

\label{sec:misdated}

SciSciNet dates some older journal papers by the year in which they were put online rather than the year in which they were published. For example, the paper with DOI 10.1111/j.1601-5223.1940.tb03248.x appeared in 1940 but is dated 2010. Such records are concentrated in 2008 and 2009, when they make up 1.6\% and 2.7\% of all \texttt{Journal} records.

These records distort the thresholds. About 50\% of them receive no citation within ten years of their recorded year and are therefore not eligible. The misdated records that are cited, however, often have high CD10 scores, because few later papers cite their much older references. In 2008 and 2009, 34\% and 41\% of these cited misdated records exceed the field-and-year-specific thresholds, compared with ten percent of all papers.

To exclude such records, we treat a record as misdated if the year in its DOI is at least three years earlier than the publication year recorded in SciSciNet. The reverse, a DOI year later than the recorded year, is common and harmless, because publishers also assign DOIs to older papers when they digitize them. The rule is only approximate. It misses misdated records whose DOI contains no year and flags some correctly dated records, for example when digits in the DOI are a journal code rather than a year. It flags 317,795 records, 73\% of which carry the DOI prefixes of the publisher Wiley (10.1111 and 10.1002).

We remove all flagged records as focal papers, that is, from the reference populations and from the publication lists of all authors, so that they enter neither the thresholds nor the career profiles. Of the flagged records, 106,355 would otherwise belong to the CD10 reference population, about half a percent of it. In the long career sample, 7.9\% of the authors have at least one flagged record, and 84\% of these records are recorded at career ages 20 through 40, where they would raise the share of highly disruptive papers late in the career.

We keep the flagged records in the citation network, however, because their citation links are correct apart from the year, and removing them would delete these correct citations as well. As citing papers, they can still distort the CD scores of other papers. Because their recorded year is too late, a citation they make can fall outside the citation window of the cited paper although it actually falls inside. To gauge this, we re-date the flagged records by the year in their DOI.\footnote{We do not re-date a record if its DOI year is implausible, that is, if at least half of its references appeared more than one year after the DOI year or, for records without references, if at least half of the papers citing it appeared more than one year before the DOI year. This applies to 15\% of the flagged records, mostly Wiley DOIs in which a journal code was read as a year. These records keep the year recorded in SciSciNet.} This moves 0.21\% of all citations within the ten-year windows of the reference population into the window of the cited paper. The slopes for career ages 0 through 40 then become $-$3.28 percentage points per decade under the pooled threshold and 0.09 under field-and-year-specific thresholds, compared with $-$3.31 and 0.07 in the main analysis, so none of the slopes changes by more than one standard error. Misdated citing records therefore do not affect our conclusions.

\subsection{Coverage across career ages and selection}
\label{sec:career_coverage}
Not every researcher in the long career sample has an eligible paper at every career age. The question is whether authors without an eligible paper at the start of their careers differ systematically from authors with one. Table~\ref{tab:career_coverage} shows how many of the 67,667 linked authors with a field and career ages 0 through 40 remain in the analysis.

\begin{table}[htbp]
\centering
\small
\caption{Authors and observations in the long career sample}
\label{tab:career_coverage}
\begin{tabular}{lrr}
\toprule
 & CD10 & CD5 and CD10 \\
\midrule
Authors linked, with field, ages 0--40 & 67,667 & 67,667 \\
Authors with a paper at career age 0 & 65,090 & 65,090 \\
Authors with at least one eligible paper & 60,869 & 60,281 \\
Author and age cells & 942,381 & 910,665 \\
Authors with an eligible paper at career age 0 & 28,499 & 26,830 \\
Authors with an eligible paper at career age 40 & 29,176 & 28,479 \\
\bottomrule
\end{tabular}
\end{table}

Coverage is low at the start of careers, with 43.78\% at career age 0, and high at the end, with 85.22\% at career age 40. It rises gradually over the first decade. The low share at the start is mainly due to missing references. Of the 88,213 author-paper pairs at career age 0, 44,707 have no reference in the restricted network, in line with \citet{holst2026dataset}, who show that references of older papers are often missing in SciSciNet. Because we exclude papers without references, papers whose references are missing entirely cannot inflate the CD scores in our data. Authors without an eligible paper at career age 0 are not dropped, however. Their papers at later career ages still enter the profiles and the regressions with author fixed effects.

To test whether these authors differ, we divide the authors with a paper at career age 0 into those whose paper is eligible and those whose paper is not and compare their shares at career ages 1 through 40 within the same field, entry year and career age. Under field-and-year-specific thresholds, authors without an eligible paper at career age 0 have, at career ages 1 through 40, a share of highly disruptive papers that is 2.26 percentage points higher ($p<0.001$). In our main regressions, author fixed effects absorb this level difference. The two groups differ only slightly, however, in how their shares change over the career. Under field-and-year-specific thresholds, the slope with author fixed effects is 0.29 percentage points per decade for authors with an eligible paper at career age 0 and $-$0.30 for authors without one, compared with $-$3.02 and $-$3.80 under the pooled threshold.

As a second check, we limit the analysis to fields in which at least half of the publishing authors have an eligible paper at every career age from 0 to 40, with at least 100 publishing authors at each age. These are Biology, Mathematics and Physics, with 18,230 authors. In these fields, the slope with author fixed effects is 0.25 percentage points per decade under field-and-year-specific thresholds and $-$2.85 under the pooled threshold. In both checks, a decline thus appears only under the pooled threshold, which suggests that selection at the start of careers does not drive our results.

\section{Comparison with Cui et al.'s published career curves}
\label{sec:published}

\begin{figure}[htbp]
\centering
\includegraphics[width=\linewidth]{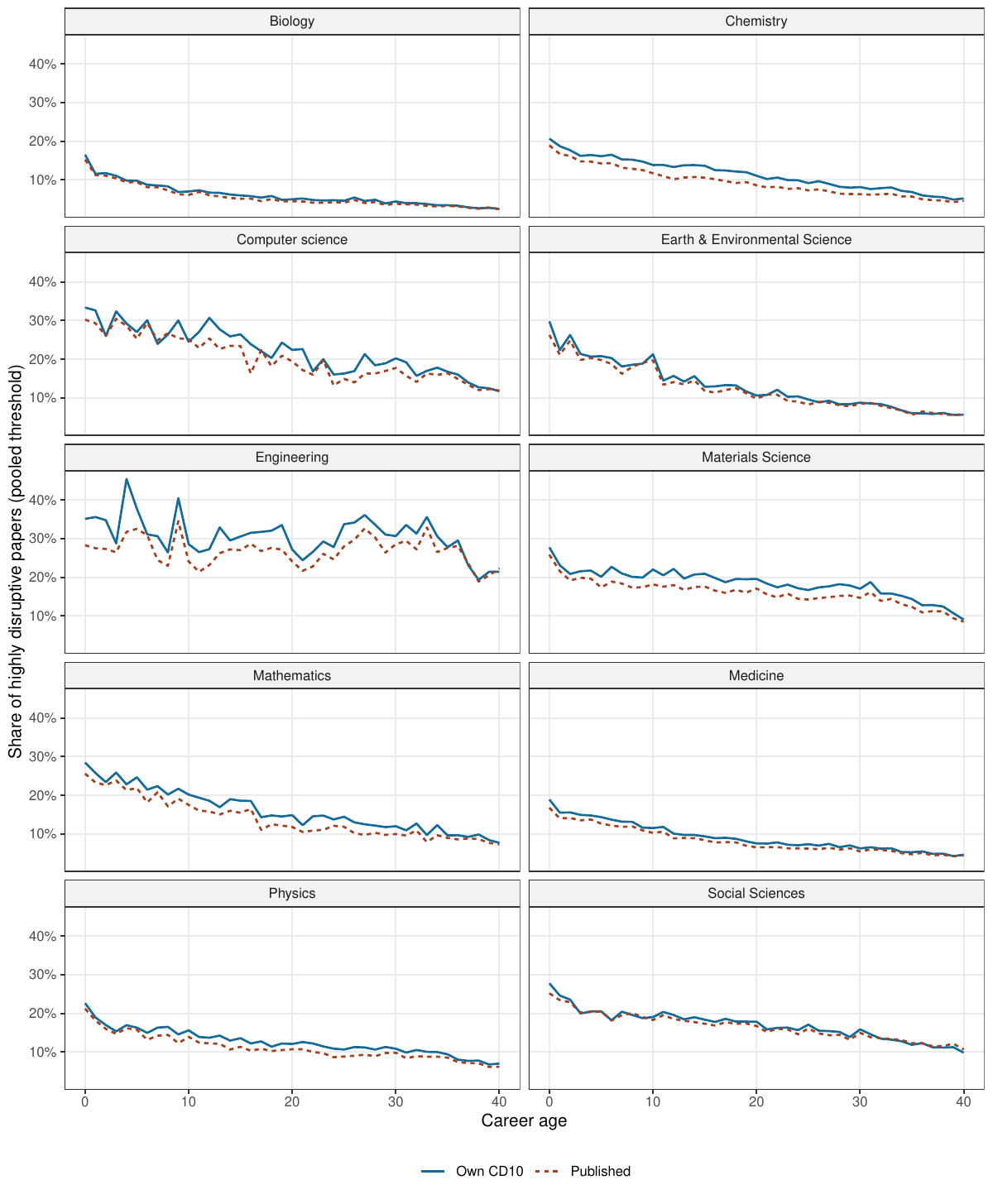}
\caption{Career curves published by Cui et al.\ and the corresponding curves based on our own CD10 scores under the pooled threshold, by field.}
\label{fig:published_comparison}
\end{figure}

Cui et al.\ release the publication lists of all authors in their data, but neither the CD10 scores of individual papers nor which of these authors belong to the long career sample they analyze. We therefore rebuild the sample using the selection rules of their released code (Section~\ref{sec:author_sample}) and calculate the CD10 scores ourselves. This appendix assesses how closely the resulting career profiles reproduce their published career curves. Cui et al.'s materials give only aggregate values, namely the share of highly disruptive papers in each of the ten fields at every career age from 0 to 40, averaged across researchers, 410 values in total. Table~\ref{tab:published_cd10} compares these aggregate values with the corresponding averages in our long career sample under the pooled threshold, and Figure~\ref{fig:published_comparison} shows the curves for each field over career age. Keeping Arts and Humanities publications in the reference population brings our curves slightly closer to Cui et al.'s, with a mean absolute gap of 1.42 instead of 1.73 percentage points. Cui et al. do not state whether their reference population includes these publications. We exclude them from the reference population as well as from the career profiles, because they do not belong to Cui et al.'s ten field groups.

\begin{table}[htbp]
\centering
\caption{Our CD10 shares and the published career curves}
\label{tab:published_cd10}
\small
\begin{tabular}{lrr}
\toprule
Quantity & Published & Own CD10 \\
\midrule
Mean share at career age 0 & 23.35\% & 26.09\% \\
Mean relative change from career age 0 to 40 & $-66.04$\% & $-69.51$\% \\
Mean absolute curve gap (pp) & -- & 1.73 \\
Mean correlation within fields & -- & 0.974 \\
\bottomrule
\end{tabular}
\begin{minipage}{\linewidth}\vspace{4pt}\footnotesize \emph{Notes.} Long career sample, pooled threshold. The first two rows weight the ten fields equally, unlike the author weighted shares in the main text. For each of the 410 combinations of field and career age, we take the absolute difference between our share and the published one. The mean absolute curve gap is the average of these differences, in percentage points. The correlation within fields measures how similar the curves are in shape, not in level.\end{minipage}
\end{table}

\clearpage
\section{Long career sample: author fixed effects and robustness}
\label{sec:regressions}

In this appendix, we report further results for the long career sample.

\subsection{Author fixed effects}
\label{sec:author_fe}

Table~\ref{tab:author_fe} reports the slopes \(10\gamma_G\) from Equation~\eqref{eq:fe_slope} for ages 0 through 40, for ages 1 through 40 and 10 through 40, and without the 3,107 authors whose recorded careers end exactly at career age 40. Excluding them leaves the slope under field-and-year-specific thresholds essentially unchanged at 0.07 percentage points per decade.

\begin{table}[htbp]
\centering
\caption{Linear career-age slopes with author fixed effects}
\label{tab:author_fe}
\small
\begin{tabular}{llrrrr}
\toprule
Ages & Authors included & Pooled & Year only & \shortstack{Field-and-year-\\specific} & Authors \\
\midrule
0\textendash 40 & All authors & $-3.31^{***}$ (0.11) & $-0.16^{***}$ (0.04) & $0.07\phantom{^{***}}$ (0.04) & 60,869 \\
1\textendash 40 & All authors & $-3.09^{***}$ (0.08) & $-0.14^{**}\phantom{^{*}}$ (0.05) & $0.11^{*}\phantom{^{**}}$ (0.05) & 59,974 \\
10\textendash 40 & All authors & $-2.91^{***}$ (0.09) & $-0.35^{***}$ (0.05) & $-0.07\phantom{^{***}}$ (0.06) & 56,866 \\
0\textendash 40 & Without careers ending at 40 & $-3.30^{***}$ (0.11) & $-0.17^{***}$ (0.04) & $0.07\phantom{^{***}}$ (0.04) & 57,762 \\
\bottomrule
\end{tabular}
\begin{minipage}{\linewidth}\vspace{4pt}\footnotesize \emph{Notes.} Long career sample, CD10. The coefficients show the change in an author's share of highly disruptive papers per decade of career age, in percentage points. All regressions include author fixed effects. Standard errors, clustered by author and publication year, are in parentheses. $^{*}\,p<0.05$, $^{**}\,p<0.01$, $^{***}\,p<0.001$ (two-sided). The column ``Ages'' gives the career ages included in each regression. ``Without careers ending at 40'' excludes authors whose recorded career ends exactly at career age 40. Figure~\ref{fig:main_career}, Panel B, shows the coefficient for each career age.\end{minipage}
\end{table}

Table~\ref{tab:author_fe} also reports slopes under year-specific thresholds, which are calculated separately for each publication year from the papers of all fields, using the same observations as under the other thresholds. Under year-specific thresholds, the coefficient is $-$0.16 percentage points per decade (\(p<0.001\)), a statistically significant but much smaller decline than $-$3.31 under the pooled threshold.

Table~\ref{tab:poisson} reports Poisson pseudo-maximum likelihood regressions of an author's share on career age with author fixed effects, which express the slopes in percent and, unlike a regression on the logarithm of the share, allow shares of zero. Section~\ref{sec:fe_results} discusses the results under the pooled and field-and-year-specific thresholds. Under year-specific thresholds, the share falls by 2.0 percent per decade. Across all three thresholds, the Poisson regressions thus show the same pattern as the linear regressions in Table~\ref{tab:author_fe}.

\begin{table}[htbp]
\centering
\caption{Career-age changes in percent from Poisson regressions with author fixed effects}
\label{tab:poisson}
\small
\begin{tabular}{lrrr}
\toprule
 & Pooled & Year only & \shortstack{Field-and-year-\\specific} \\
\midrule
Percent per decade & $-26.6^{***}$ (0.7) & $-2.0^{***}$ (0.5) & $0.9\phantom{^{***}}$ (0.5) \\
\midrule
Authors & 44,555 & 40,964 & 43,067 \\
\bottomrule
\end{tabular}
\begin{minipage}{\linewidth}\vspace{4pt}\footnotesize \emph{Notes.} Long career sample, CD10, career ages 0 through 40. The table shows Poisson pseudo-maximum likelihood regressions of an author's share of highly disruptive papers on career age with author fixed effects. The coefficients show the change in the share of highly disruptive papers per decade of career age, in percent, calculated as \(100\,(e^{10b}-1)\) from the coefficient \(b\) on career age. Authors whose share is zero at every career age drop out, because with author fixed effects they carry no information on changes over the career. Standard errors, clustered by author and publication year, are in parentheses. $^{*}\,p<0.05$, $^{**}\,p<0.01$, $^{***}\,p<0.001$ (two-sided).\end{minipage}
\end{table}

Table~\ref{tab:career_stage_bins} compares the same researchers at a middle and a later stage of their careers, in regressions with author fixed effects. In particular, it compares their shares at career ages 20 through 29 and 30 through 40 with those at career ages 10 through 19. Under the pooled threshold, their share is 2.80 percentage points lower at career ages 20 through 29 and 5.66 percentage points lower at career ages 30 through 40 (both \(p<0.001\)). Under year-specific thresholds, it is 0.17 percentage points lower at career ages 20 through 29 (\(p=0.126\)) and 0.64 percentage points lower at career ages 30 through 40 (\(p<0.001\)), in line with the small decline under these thresholds. Under field-and-year-specific thresholds, the differences are 0.08 and $-$0.14 percentage points and not statistically significant ($p=0.495$ and $p=0.312$). These comparisons are the within-author counterparts of the comparisons of career groups in Section~\ref{sec:contemporary_extension}.

\begin{table}[htbp]
\centering
\small
\caption{Later career stages compared with career ages 10 through 19, within the same researchers}
\label{tab:career_stage_bins}
\begin{tabular}{lrrr}
\toprule
Later ages & Pooled & Year only & \shortstack{Field-and-year-\\specific} \\
\midrule
20\textendash 29 & $-2.80^{***}$ (0.21) & $-0.17\phantom{^{***}}$ (0.11) & $0.08\phantom{^{***}}$ (0.11) \\
30\textendash 40 & $-5.66^{***}$ (0.32) & $-0.64^{***}$ (0.14) & $-0.14\phantom{^{***}}$ (0.14) \\
\bottomrule
\end{tabular}
\begin{minipage}{\linewidth}\vspace{4pt}\footnotesize \emph{Notes.} Long career sample, CD10, career ages 10 through 40 only. The coefficients show the difference in an author's share of highly disruptive papers between the career ages in the first column and career ages 10 through 19, in percentage points. All regressions include author fixed effects and use 770,310 combinations of author and career age from 56,866 authors. Standard errors, clustered by author and publication year, are in parentheses. $^{*}\,p<0.05$, $^{**}\,p<0.01$, $^{***}\,p<0.001$ (two-sided).\end{minipage}
\end{table}

\subsection{The role of scientific fields}
\label{sec:field_assignment}

To separate the roles of field and publication year in the reference population, Table~\ref{tab:field_benchmarks} compares four thresholds for the same papers, scores and authors. Field-only thresholds are calculated within each field\footnote{For the 0.01\% of papers in the CD10 reference population with several Level~0 fields, we use the field with the lowest numeric identifier.} but pooled across publication years, and year-only thresholds within each publication year but pooled across fields. With field-only thresholds, the slope is $-$3.50 percentage points per decade, even slightly steeper than the $-$3.31 under the pooled threshold. With year-only thresholds, it is $-$0.16. This comparison thus shows that the decline under the pooled threshold stems from pooling publication years, not fields, as expected if it reflects the general decline in CD scores over time.

\begin{table}[htbp]
\centering
\caption{CD10 career profiles under thresholds by field, by year or both}
\label{tab:field_benchmarks}
\small
\begin{tabular}{lrrr}
\toprule
Threshold & Age 0 & Age 40 & Slope (pp per decade) \\
\midrule
Pooled & 21.56\% & 5.81\% & $-3.31^{***}$ (0.11) \\
Field only & 23.46\% & 6.10\% & $-3.50^{***}$ (0.11) \\
Year only & 8.74\% & 8.96\% & $-0.16^{***}$ (0.04) \\
Field-and-year-specific & 9.18\% & 9.82\% & $0.07\phantom{^{***}}$ (0.04) \\
\bottomrule
\end{tabular}
\begin{minipage}{\linewidth}\vspace{4pt}\footnotesize \emph{Notes.} Long career sample, CD10. All four thresholds use the same papers, scores and authors and are calculated from the CD10 reference population. Field-only thresholds are calculated within each field across all publication years, and year-only thresholds within each publication year across all fields. The columns ``Age 0'' and ``Age 40'' show the average share of highly disruptive papers at career age 0 and at career age 40. The slopes show the change in an author's share of highly disruptive papers per decade of career age, in percentage points, using regressions with author fixed effects over career ages 0 through 40. Standard errors, clustered by author and publication year, are in parentheses. $^{*}\,p<0.05$, $^{**}\,p<0.01$, $^{***}\,p<0.001$ (two-sided).\end{minipage}
\end{table}

A second question is whether the results hold within each of the ten fields. Table~\ref{tab:domain_endpoints} therefore reports the slopes with author fixed effects separately for each of the ten fields, whereas the main regressions estimate a single slope for researchers from all fields.

\begin{table}[htbp]
\centering
\caption{Career-age slopes by field in the long career sample}
\label{tab:domain_endpoints}
\small
\begin{tabular}{lrrr}
\toprule
Field & Authors & Pooled & \shortstack{Field-and-year-\\specific} \\
\midrule
Biology & 10,486 & $-2.42^{***}$ (0.15) & $0.18^{*}\phantom{^{**}}$ (0.08) \\
Chemistry & 12,468 & $-3.84^{***}$ (0.12) & $-0.71^{***}$ (0.10) \\
Computer Science & 1,213 & $-3.32^{***}$ (0.44) & $0.90^{**}\phantom{^{*}}$ (0.27) \\
Earth \& Environmental Science & 2,970 & $-5.26^{***}$ (0.25) & $-0.76^{***}$ (0.13) \\
Engineering & 625 & $-2.54^{***}$ (0.64) & $0.88^{*}\phantom{^{**}}$ (0.35) \\
Materials Science & 3,739 & $-3.51^{***}$ (0.27) & $0.19\phantom{^{***}}$ (0.14) \\
Mathematics & 2,633 & $-4.47^{***}$ (0.20) & $0.51^{***}$ (0.13) \\
Medicine & 15,179 & $-2.82^{***}$ (0.13) & $0.56^{***}$ (0.07) \\
Physics & 5,111 & $-2.90^{***}$ (0.16) & $0.26^{*}\phantom{^{**}}$ (0.12) \\
Social Sciences & 6,445 & $-3.79^{***}$ (0.16) & $0.51^{***}$ (0.09) \\
\bottomrule
\end{tabular}
\begin{minipage}{\linewidth}\vspace{4pt}\footnotesize \emph{Notes.} Long career sample, CD10. The slopes show the change in an author's share of highly disruptive papers per decade of career age, in percentage points, using regressions with author fixed effects over career ages 0 through 40, estimated separately for each field. Fields are the ten field groups of Cui et al. The column ``Authors'' gives the number of authors in each regression. Thresholds are calculated from the CD10 reference population, as in Table~\ref{tab:field_benchmarks}. Standard errors, clustered by author and publication year, are in parentheses. $^{*}\,p<0.05$, $^{**}\,p<0.01$, $^{***}\,p<0.001$ (two-sided).
\end{minipage}
\end{table}

Finally, we check whether the assignment of authors to fields matters. In the main analysis, we assign each author the most frequent field across their papers and break ties by the field's numeric identifier. Excluding the 1,376 authors with such a tie leaves the thresholds unchanged and hardly changes the slopes, which are $-$3.30 percentage points per decade under the pooled threshold and 0.07 under field-and-year-specific thresholds, compared with $-$3.31 and 0.07 with all authors.

\subsection{Other percentiles for classifying papers as highly disruptive}
\label{sec:top_tail}
In the main analysis, papers at or above the 90th percentile, the top ten percent, count as highly disruptive. We test whether this choice matters by also using the 95th and 80th percentiles, that is, the top five and twenty percent, under pooled, year-specific and field-and-year-specific thresholds. All nine specifications use the same papers and authors, and each threshold is calculated from the CD10 reference population.

Table~\ref{tab:top_tail} reports the slopes with author fixed effects. Under the pooled threshold, they range from $-$4.05 to $-$1.82 percentage points per decade, depending on whether the top five, ten or twenty percent of papers count as highly disruptive. Under field-and-year-specific thresholds, in contrast, they range from 0.03 to 0.07, so none of the three percentiles shows a decline, just as with the top ten percent in the main analysis.

\begin{table}[htbp]
\centering
\caption{Career-age slopes at other percentiles}
\label{tab:top_tail}
\small
\begin{tabular}{lrr}
\toprule
Threshold & Top share & Slope (pp per decade) \\
\midrule
Pooled & 5\% & $-1.82^{***}$ (0.07) \\
Pooled & 10\% & $-3.31^{***}$ (0.11) \\
Pooled & 20\% & $-4.05^{***}$ (0.14) \\
Year only & 5\% & $-0.06^{*}\phantom{^{**}}$ (0.03) \\
Year only & 10\% & $-0.16^{***}$ (0.04) \\
Year only & 20\% & $-0.50^{***}$ (0.07) \\
Field-and-year-specific & 5\% & $0.05\phantom{^{***}}$ (0.03) \\
Field-and-year-specific & 10\% & $0.07\phantom{^{***}}$ (0.04) \\
Field-and-year-specific & 20\% & $0.03\phantom{^{***}}$ (0.07) \\
\bottomrule
\end{tabular}
\begin{minipage}{\linewidth}\vspace{4pt}\footnotesize \emph{Notes.} Long career sample, CD10, career ages 0 through 40. All nine specifications use the same papers and authors, and all thresholds are calculated from the CD10 reference population. ``Top share'' is the share of papers counted as highly disruptive. The slopes show the change in an author's share of highly disruptive papers per decade of career age, in percentage points, using regressions with author fixed effects. Standard errors, clustered by author and publication year, are in parentheses. $^{*}\,p<0.05$, $^{**}\,p<0.01$, $^{***}\,p<0.001$ (two-sided).\end{minipage}
\end{table}

\subsection{CD5 and comparison on common papers}
\label{sec:cd5}

In this robustness test, we examine whether the difference between the results under the two thresholds persists when we use CD5 instead of CD10. CD5 counts citing papers published from \(T+1\) through \(T+5\). Because citations are recorded through 2020, it is available for papers published through 2015. Papers must meet the same requirements as for CD10, namely at least one reference and at least one citation, but the citation must fall within five years. The resulting reference population contains 25,929,305 papers, from which we calculate the thresholds. The rows for CD5 in Table~\ref{tab:cd5_profiles} report the estimated coefficients from regressions with author fixed effects.

Because the two windows cover different papers, Table~\ref{tab:cd5_profiles} also reports the slopes on a common sample of papers published through 2010 that are eligible under both windows. Since the long career sample ends in 2010, all of its papers that are eligible for CD5 are also eligible for CD10. The two CD5 rows therefore use the same papers and differ only in the pooled threshold, which for all papers also draws on papers published from 2011 through 2015. Under the pooled threshold, the slopes are $-$3.68 and $-$3.40 percentage points per decade with CD5, for all and for common papers, and $-$3.31 and $-$3.35 with CD10, respectively. Under field-and-year-specific thresholds, they are 0.13 in both CD5 rows, a small increase, and 0.07 in both CD10 rows.
\begin{table}[htbp]
\centering
\caption{Career slopes by citation window}
\label{tab:cd5_profiles}
\small
\begin{tabular}{lrrr}
\toprule
Window and papers & Pooled & Year only & \shortstack{Field-and-year-\\specific} \\
\midrule
CD10, all papers (main analysis) & $-3.31^{***}$ (0.11) & $-0.16^{***}$ (0.04) & $0.07\phantom{^{***}}$ (0.04) \\
CD10, common papers & $-3.35^{***}$ (0.11) & $-0.18^{***}$ (0.05) & $0.07\phantom{^{***}}$ (0.05) \\
CD5, all papers & $-3.68^{***}$ (0.10) & $-0.11^{*}\phantom{^{**}}$ (0.05) & $0.13^{**}\phantom{^{*}}$ (0.05) \\
CD5, common papers & $-3.40^{***}$ (0.09) & $-0.11^{*}\phantom{^{**}}$ (0.05) & $0.13^{**}\phantom{^{*}}$ (0.05) \\
\bottomrule
\end{tabular}
\begin{minipage}{\linewidth}\vspace{4pt}\footnotesize \emph{Notes.} Long career sample, ages 0 through 40. CD5 counts citations within five years after publication, and its thresholds are calculated from the CD5 reference population. ``Common papers'' are papers published through 2010 that are eligible under both CD5 and CD10, so both windows use the same reference papers and the same author-paper pairs. The coefficients show the change in an author's share of highly disruptive papers per decade of career age, in percentage points, using regressions with author fixed effects. Standard errors, clustered by author and publication year, are in parentheses. $^{*}\,p<0.05$, $^{**}\,p<0.01$, $^{***}\,p<0.001$ (two-sided).\end{minipage}
\end{table}

\clearpage

\section{Details on the comparison of career stages}
\label{sec:career_stages}

In this appendix, we report further results for the comparisons of career groups in Section~\ref{sec:contemporary_extension} and describe how we calculate the differences one would expect if the career decline under the pooled threshold were driven entirely by career age. All comparisons use the same inclusion criteria, citation window, field assignment and thresholds as in the main analysis.

\subsection{Further details on the five comparisons}
\label{sec:stages_common}

Table~\ref{tab:career_stage_contemporary} adds two results to Figure~\ref{fig:contemporary}. It reports the five comparisons also under year-specific thresholds, and it reports them without weights, so that each combination of author, field and year counts equally (Panel B). As in Section~\ref{sec:contemporary_extension}, all five comparisons use the same 336 combinations of field and year from 1990 through 2010.

\begin{table}[htbp]
\centering
\small
\caption{Five comparisons of career groups publishing in the same field and year}
\label{tab:career_stage_contemporary}
\begin{tabular}{llrrr}
\toprule
Later ages & Earlier ages & Pooled & Year only & \shortstack{Field-and-year-\\specific} \\
\midrule
\multicolumn{5}{l}{\emph{A. Weighted}} \\
20\textendash 40 & 0\textendash 5 & $-0.16^{**}\phantom{^{*}}$ (0.05) & $-0.25^{***}$ (0.05) & $-0.17^{**}\phantom{^{*}}$ (0.06) \\
20\textendash 40 & 1\textendash 5 & $0.34^{***}$ (0.05) & $0.28^{***}$ (0.05) & $0.35^{***}$ (0.06) \\
20\textendash 40 & 6\textendash 10 & $0.22^{***}$ (0.05) & $0.17^{**}\phantom{^{*}}$ (0.06) & $0.19^{***}$ (0.05) \\
20\textendash 29 & 10\textendash 19 & $0.16^{***}$ (0.04) & $0.12^{**}\phantom{^{*}}$ (0.04) & $0.14^{***}$ (0.04) \\
30\textendash 40 & 10\textendash 19 & $0.57^{***}$ (0.07) & $0.55^{***}$ (0.07) & $0.58^{***}$ (0.07) \\
\midrule
\multicolumn{5}{l}{\emph{B. Unweighted}} \\
20\textendash 40 & 0\textendash 5 & $-0.31^{***}$ (0.04) & $-0.46^{***}$ (0.05) & $-0.42^{***}$ (0.06) \\
20\textendash 40 & 1\textendash 5 & $0.10^{*}\phantom{^{**}}$ (0.04) & $0.02\phantom{^{***}}$ (0.05) & $0.08\phantom{^{***}}$ (0.06) \\
20\textendash 40 & 6\textendash 10 & $0.02\phantom{^{***}}$ (0.04) & $-0.05\phantom{^{***}}$ (0.05) & $-0.01\phantom{^{***}}$ (0.05) \\
20\textendash 29 & 10\textendash 19 & $0.03\phantom{^{***}}$ (0.03) & $-0.03\phantom{^{***}}$ (0.03) & $-0.01\phantom{^{***}}$ (0.04) \\
30\textendash 40 & 10\textendash 19 & $0.28^{***}$ (0.05) & $0.27^{***}$ (0.07) & $0.32^{***}$ (0.07) \\
\bottomrule
\end{tabular}
\begin{minipage}{\linewidth}\vspace{4pt}\footnotesize \emph{Notes.} Broader author sample, CD10, publication years 1990 through 2010. The coefficients show the difference in the share of highly disruptive papers between the later and the earlier career group, in percentage points, from the regression with field-by-year fixed effects in Section~\ref{sec:contemporary_extension}. Positive values indicate a higher share in the later group. All comparisons use the same 336 combinations of field and year. Panel A uses the weights of Section~\ref{sec:contemporary_extension}, and Panel B counts each combination of author, field and year equally. Standard errors, clustered by author and by field and year, are in parentheses. $^{*}\,p<0.05$, $^{**}\,p<0.01$, $^{***}\,p<0.001$ (two-sided).
\end{minipage}
\end{table}

\subsection{Calculation of the expected differences}
\label{sec:expected}

This subsection shows how we calculate the differences between two career groups one would expect, holding everything else constant, if the career decline under the pooled threshold in the long career sample were driven entirely by career age. Figure~\ref{fig:contemporary} shows these differences as hollow points. To calculate them, we take the coefficients \(\beta_k\) of Equation~\eqref{eq:fe_profile} under the pooled threshold and express each career age \(k\) relative to the average share at career age 0, \(s_0\), as \(r_k=1+\beta_k/s_0\). Thus \(r_k\) is the share at career age \(k\) as a multiple of the share at career age 0. If age lowered the share by the same proportion in every field and year, an author at career age \(k\) would have the share \(c_{fy}\,r_k\) in field \(f\) and year \(y\), where \(c_{fy}\) is the share of an author at career age 0 in that field and year. We choose \(c_{fy}\) so that the earlier group matches its observed share, which gives the expected difference \(\bar s_{E,fy}\,(\bar r_{L,fy}/\bar r_{E,fy}-1)\), where \(\bar s_{E,fy}\) is the observed share of the earlier group and \(\bar r_{E,fy}\) and \(\bar r_{L,fy}\) are the means of \(r_k\) over the authors of the earlier and the later group. We average these differences over fields and years with the weights of Section~\ref{sec:contemporary_extension}. Table~\ref{tab:expected} reports them next to the observed differences. If we replace the career-age coefficients \(\beta_k\) by the single linear slope \(\gamma\) of Equation~\eqref{eq:fe_slope}, that is, \(r_k=1+\gamma k/s_0\), the expected differences range from $-$1.58 to $-$3.32 percentage points instead of from $-$1.87 to $-$4.26.

\begin{table}[htbp]
\centering
\caption{Observed differences and differences expected under an effect of age}
\label{tab:expected}
\small
\begin{tabular}{llrrrr}
\toprule
 & & & & \multicolumn{2}{c}{Expected} \\
\cmidrule(lr){5-6}
Later ages & Earlier ages & \shortstack{Share of\\earlier group} & Observed & \shortstack{Age\\coefficients} & \shortstack{Linear\\slope} \\
\midrule
20\textendash 40 & 0\textendash 5 & 8.70 & $-$0.17 & $-$4.26 & $-$3.32 \\
20\textendash 40 & 1\textendash 5 & 8.17 & 0.35 & $-$3.73 & $-$3.05 \\
20\textendash 40 & 6\textendash 10 & 8.34 & 0.19 & $-$3.13 & $-$2.66 \\
20\textendash 29 & 10\textendash 19 & 8.28 & 0.14 & $-$1.87 & $-$1.58 \\
30\textendash 40 & 10\textendash 19 & 8.28 & 0.58 & $-$3.47 & $-$3.17 \\
\bottomrule
\end{tabular}
\begin{minipage}{\linewidth}\vspace{4pt}\footnotesize \emph{Notes.} Broader author sample, CD10, field-and-year-specific thresholds, publication years 1990 through 2010, weighted as in Section~\ref{sec:contemporary_extension}. ``Share of earlier group'' is the share of highly disruptive papers in the earlier group, in percent. The other three columns show by how many percentage points the share of the later group differs from that of the earlier group, so that negative values indicate a lower share in the later group. In the first row, for example, the later group has an observed share of 8.53 percent (8.70 minus 0.17) but would have a share of 4.44 percent (8.70 minus 4.26) if the career decline under the pooled threshold were driven entirely by career age. ``Observed'' is the estimated difference from Table~\ref{tab:career_stage_contemporary}. The two expected columns are based on the career-age coefficients of Equation~\eqref{eq:fe_profile} or on the linear slope of Equation~\eqref{eq:fe_slope} (Appendix~\ref{sec:expected}).\end{minipage}
\end{table}

\end{document}